# Suppression of Charge Density Wave in Single Layer $TiSe_2$ by Interfacial Effect

Yongqing Cai[1,2†], Zixuan Wu[2†], Yunlong Liu[2†], Ruohan Lv[2], Jingya Guo[2], Zixuan Ning[2], Vladimir Vasilyevich Uglov[3], Jijun Zhao[4,5], Huimin Zhang[1,2,3,a)]

[1]Key Laboratory of Materials Modification by Laser, Ion and Electron Beams (Dalian University of Technology), Ministry of Education, Dalian 116024, China

[2]Department of Physics, Dalian University of Technology, Dalian, 116024, China

[3]DUT-BSU Joint Institute, Dalian University of Technology, Dalian 116024, China

[4]Guangdong Basic Research Center of Excellence for Structure and Fundamental Interactions of Matter, Guangdong Provincial Key Laboratory of Quantum Engineering and Quantum Materials, School of Physics, South China Normal University, Guangzhou 510006, China

[5]School of Physics, South China Normal University, Guangzhou 510631, China

[†]These authors contributed equally: Yongqing Cai, Zixuan Wu, Yunlong Liu

[a)]Author to whom correspondence should be addressed: huiminzhang@dlut.edu.cn

## Abstract

The stability of charge density wave (CDW) in the two-dimensional limit offers crucial insights into strongly correlated electronic systems. Although reducing material dimensionality effectively modulates CDW states, the influence of the substrate interface remains pivotal and warrants further investigation. In this study, we examine the evolution of CDW order in epitaxially grown single layer $TiSe_2$ on different substrates. We observe that the $2 \times 2$ CDW order persists in single layer $TiSe_2$ on bilayer graphene, yet it becomes suppressed when the material is interfaced with an $SrTiO_3(111)$ substrate. Notably, the CDW order is fully restored in bilayer $TiSe_2$ films grown on $SrTiO_3(111)$ substrates. Through comparative analysis of the growth mode, thermal stability, and electron doping in $TiSe_2/SrTiO_3(111)$ heterostructures, we attribute the suppression of the CDW phase to strong interfacial bonding between $TiSe_2$ and the substrate. Our findings highlight the tunability of CDW via interfacial engineering in single layer transition metal dichalcogenides, paving the way for nanoscale control of correlated quantum states.

Charge density wave (CDW) is a periodic modulation in electronic charge density, accompanied by a rearrangement of the underlying ionic lattice, which spontaneously reduces the translational symmetry of the material. It occurs due to the instabilities either in the Fermi surface or lattice and gets amplified by the electron-phonon coupling[1]. The CDW order has been one of the most ubiquitous electronic orders in quantum materials, but a comprehensive microscopic understanding of CDW is yet to be reached. Transition metal dichalcogenides (TMDCs), a layered material family with a transition metal layer sandwiched by two chalcogen (S, Se, Te) layers, have been a model system in studying CDW orders[2]. Among the TMDCs, $TiSe_2$[3–8] exhibits a typical chiral CDW phase, with mirror reflection, space inversion and rotational inversion symmetry all broken. It is expected that additional symmetries may be broken through the coupling to the atomic displacements, which are the key in understanding the properties of charge-ordered systems. For example, entanglement between CDW and magnetic order is reported in FeGe[9] and may account for the 3D quantum Hall effect in ZrTe5[10]. Moreover, the competitions between CDW order and superconductivity are observed in $Cu_xTiSe_2$[11] and Kagome superconductors $CsV_3Sb_5$[12,13].

Despite emergent quantum phenomena, how to tune the CDW phase with minimum changes brought to the material system turns out to be a critical issue. Low dimensionality could be one of the most efficient approaches. The quasi-2D nature and relatively weak interlayer interaction in TMDCs enables the stability of their single layer format. For ultrathin 2D layers, the carrier doping is easier to achieve and control. Moreover, the reduced dimensionality will introduce enhanced quantum fluctuations and correlation. As the thickness of a material decreases towards the 2D limit, the CDW transition temperature can change, sometimes even increasing significantly, indicating the enhanced role of electronic interactions in this regime. For example, single layer $TiSe_2$ undergoes a CDW phase transition $T_c$ = 232 K[14,15], higher than the bulk with $T_c$ = 200 K[16]. Of particular interest tunneling parameter is the interfacial effect, which is inevitable in single layer limit. Emergent quantum phenomena are previously reported, such as interface-enhanced superconductivity in single layer FeSe/$SrTiO_3$ (STO) (001)[17] and interface-induced CDW in single layer and bilayer $SnSe_2$[18]. Previously, single layer $TiSe_2$ film has been grown on bilayer graphene[19], HOPG[20], $MoS_2$[21], hBN[22], and rutile $TiO_2$ (100)[23]. The CDW order can either be enhanced in single layer $TiSe_2$ when interfaced with bilayer graphene[19] and HOPG[20], or nearly the same when interfaced with graphite or hBN[22], or suppressed in the $MoS_2$[21], rutile $TiO_2$ (100)[23] cases. Even though the CDW mechanism in $TiSe_2$ is still under debatable, the substrate effect offers a way to control correlated quantum states.

In this study, we report the epitaxial growth of single layer $TiSe_2$ films on a new substrate, STO(111), denoted as $TiSe_2$/STO(111) hereafter. By comparison with the CDW phase in single layer $TiSe_2$ on bilayer graphene (BLG) and, denoted as $TiSe_2$/BLG. We find that while the $2 \times 2$ CDW persists in the single layer $TiSe_2$/BLG, it is suppressed in the single layer $TiSe_2$/STO(111). Interestingly, the CDW order is reestablished in bilayer $TiSe_2$/STO(111). In comparison with $TiSe_2$/BLG, the varied growth mode, thermal stability and charge doping confirms a stronger interfacial bonding in the $TiSe_2$/STO(111) heterostructure, causing the suppression of CDW order in single layer $TiSe_2$/STO(111).

The single layer $TiSe_2$ films were grown by molecular beam epitaxy (MBE). A nitrogen-doped SiC(0001) wafer (0.1 Ω·cm) was graphitized by heating to 1300°C to obtain a bilayer graphene terminated surface as the substrate. The Nb-doped STO(111) substrate (0.7wt%) was first degassed at 500°C and then subsequently annealed at 900°C for one hour. During film growth, high-purity Ti (99.99%) and Se (99.999%) sources were evaporated from a home-made Ta boat and standard Knudsen diffusion cell, respectively. The growth temperature for $TiSe_2$/BLG and $TiSe_2$/STO(111) films are ~200°C. Our experiments were conducted in an Omicron LT-STM (low-temperature scanning tunneling microscopy) system connected with an MBE chamber for *in-situ* film deposition with a base pressure better than $2 \times 10^{-10}$ mbar. After the MBE growth, the samples were immediately transferred to LT-STM for characterization at $T = 4.5$ K. A polycrystalline Tungsten tip was used after calibration on the Ag/Si(111) sample. STM topographic images were acquired in a constant current mode. Tunneling spectra were measured by disabling the feedback circuit, sweeping the sample bias $V$, and then extracting the differential conductance dI/dV using a standard lock-in technique with a small bias modulation of 20 meV at 987.5 Hz, unless otherwise specified.

As shown in Fig. 1(a), $TiSe_2$ is a two-dimensional material in which hexagonal layers of Ti are sandwiched between two layers of Se. Strong bonding occurs within each layer, while the interlayers are weakly bound to each other by van der Waals interactions. $TiSe_2$ crystallizes in the space group $\bar{P}3m1$ with lattice constant $a$ = 3.56 Å, $c$ = 6.35 Å, and is well-known for exhibiting a CDW transition. From bulk to single layer limit, the CDW wave vector changes from 3D ($2 \times 2 \times 2$) to 2D ($2 \times 2$) periodicity (Fig. 1(b)).

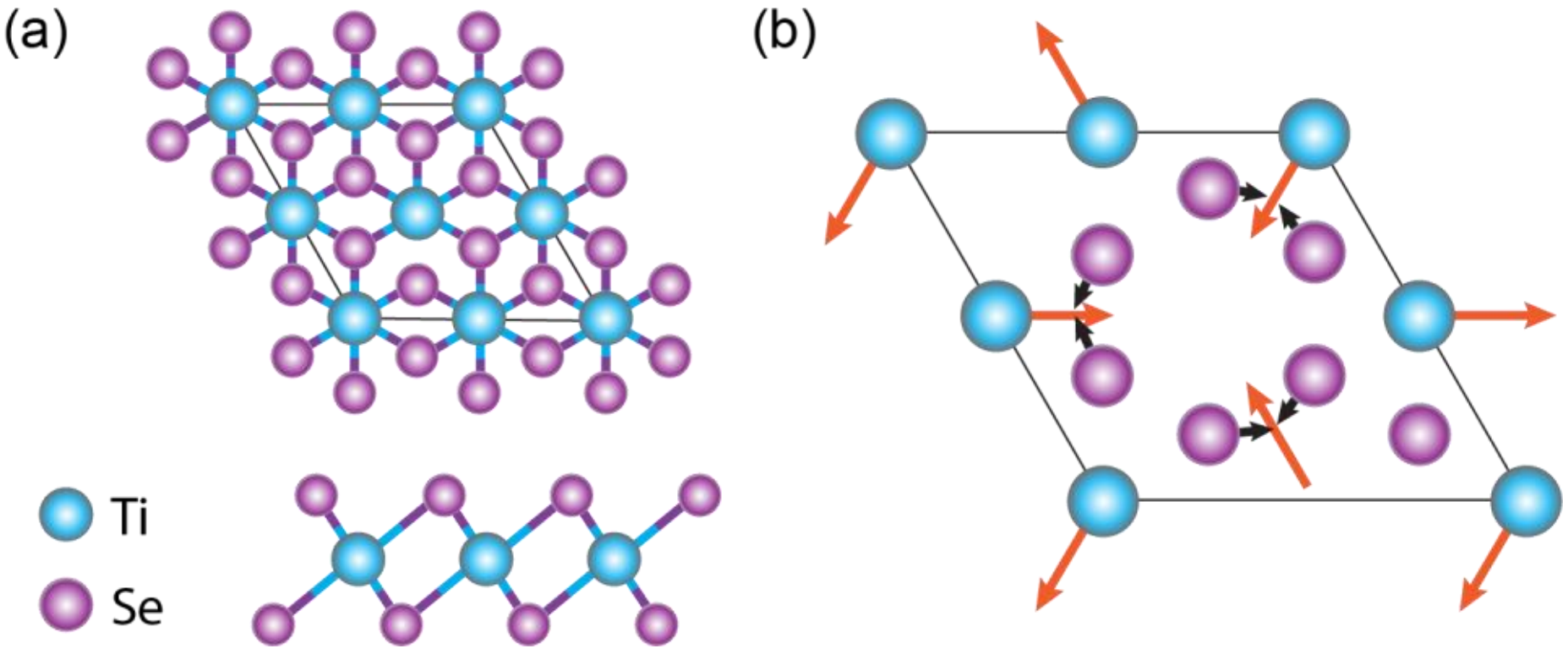

**Fig. 1. Schematic of single layer $TiSe_2$.** (a) Top (upper panel) and side (lower panel) view of single layer $TiSe_2$. (b) Displacement of top layer Se atoms resulting a $2 \times 2$ CDW in single layer $TiSe_2$.

The weak interlayer van der Waals interactions make the preparation of single layer $TiSe_2$ film available. Fig. 2(a) shows the topographic morphology of single layer $TiSe_2$ grown on BLG at a substrate temperature of 208°C. The growth of the $TiSe_2$ film displays a Volmer–Weber growth mode (schematically shown in Fig. S1). The first layer $TiSe_2$ film forms patches on BLG substrate, and before it forms a complete layer, the second layer starts to grow on the first layer patches. Cross-step growth of the $TiSe_2$ film on the BLG substrates is constantly seen (Fig. 2(b)), confirming its quasi-2D nature. The atomic resolution image of single layer film across the step terrace in Fig. 2(c) reveals a continuous crystalline lattice without additional defects. The height of single layer film is measured to be ~0.6 nm (Fig. 2(d)), consistent with the lattice constant $c$ in $z$ direction.

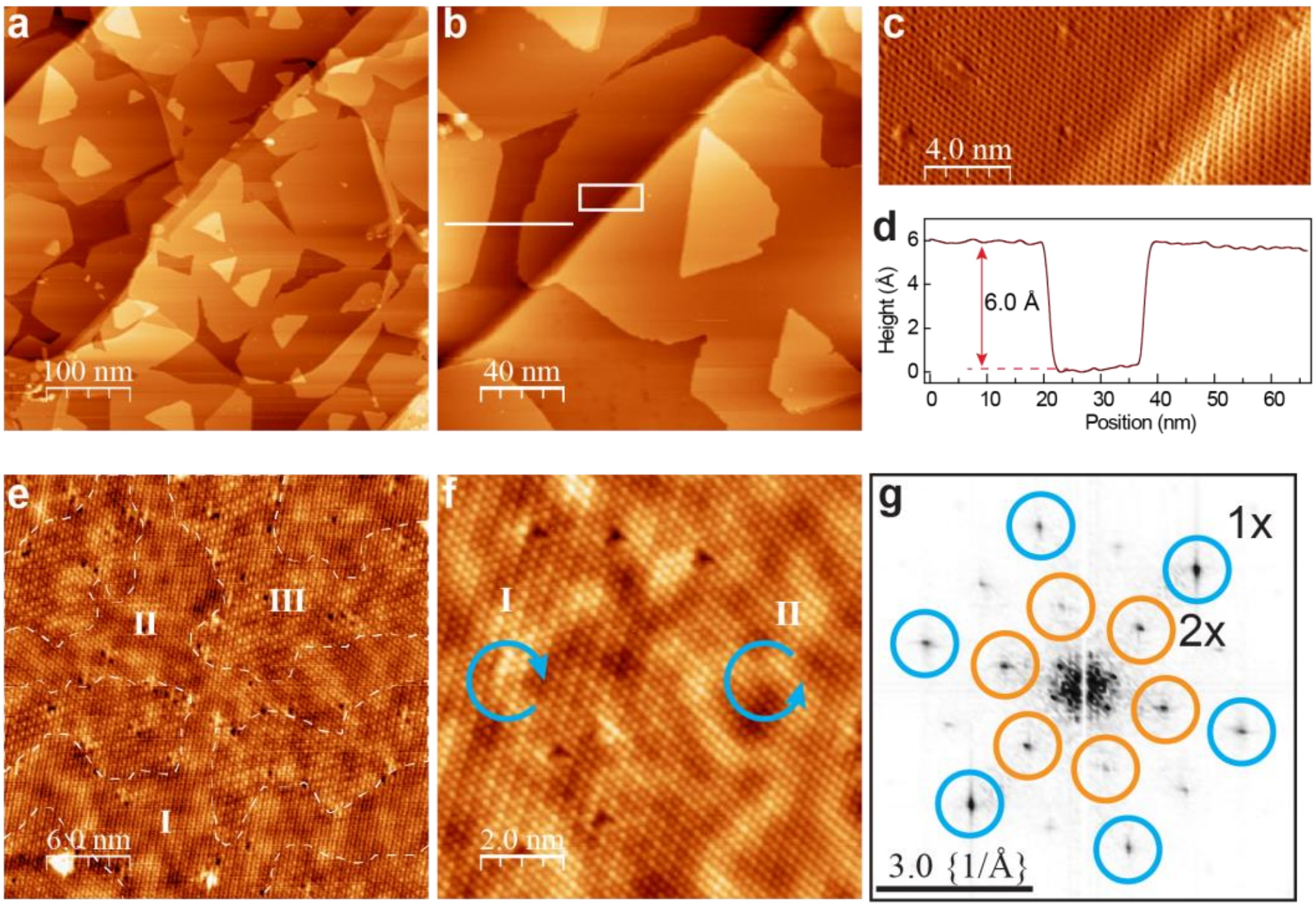

**Fig. 2. Single layer $TiSe_2$ film grown on bilayer Graphene/SiC(0001) substrates.** (a) Topographic STM morphology of MBE grown $TiSe_2$ films grow on bilayer Graphene/SiC(0001) substrates. Setpoint: $V$ = 4.0 V, $I$ = 10 pA. (b) $TiSe_2$ film across the step terrace. Setpoint: $V$ = 4.0 V, $I$ = 10 pA. (c) Deviation of the region marked by white square in (b). Setpoint: $V$ = 0.19 V, $I$ = 100 pA. (d) Line profile marked by the white line in (b). (e) Atomic resolution STM image revealing the CDW in single layer $TiSe_2$/BLG films. Setpoint: $V$ = -0.35 V, $I$ = 50 pA. Different regions are marked as I, II, and III. (f) Zoom-in of the CDW order with different chirality. Setpoint: $V$ = 0.19 V, $I$ = 100 pA. (g) FFT of (f). Orange and cyan circles mark the reciprocal lattice points of the $1 \times 1$ crystalline lattice and $2 \times 2$ CDW order, respectively.

The atomic resolution image in Fig. 2(e) (also Fig. S2) clearly resolves a $2 \times 2$ CDW in the single layer $TiSe_2$. Note that the CDW order displays a multi-domain feature, which is consistent with the chiral CDW signal featured by different intensity of the $2 \times 2$ modulation in fast Fourier transform (FFT) images (Fig. S3). A zoom-in of the chiral CDW is shown in Fig. 2(f), where two regions with clockwise and anticlockwise chirality are shown. The observed chiral CDW pattern in single layer $TiSe_2$/BLG is consistent with that in bulk $TiSe_2$[24]. The $2 \times 2$ periodicity is further corroborated by the FFT image in Fig. 2(g), which unambiguously confirms the presence of CDW order. Interestingly, the $2 \times 2$ CDW persists across the substrate step terrace (Fig. 2(c)), further confirming the two-dimensional nature of the CDW ordering with respect to the disturbance of substrate step terraces.

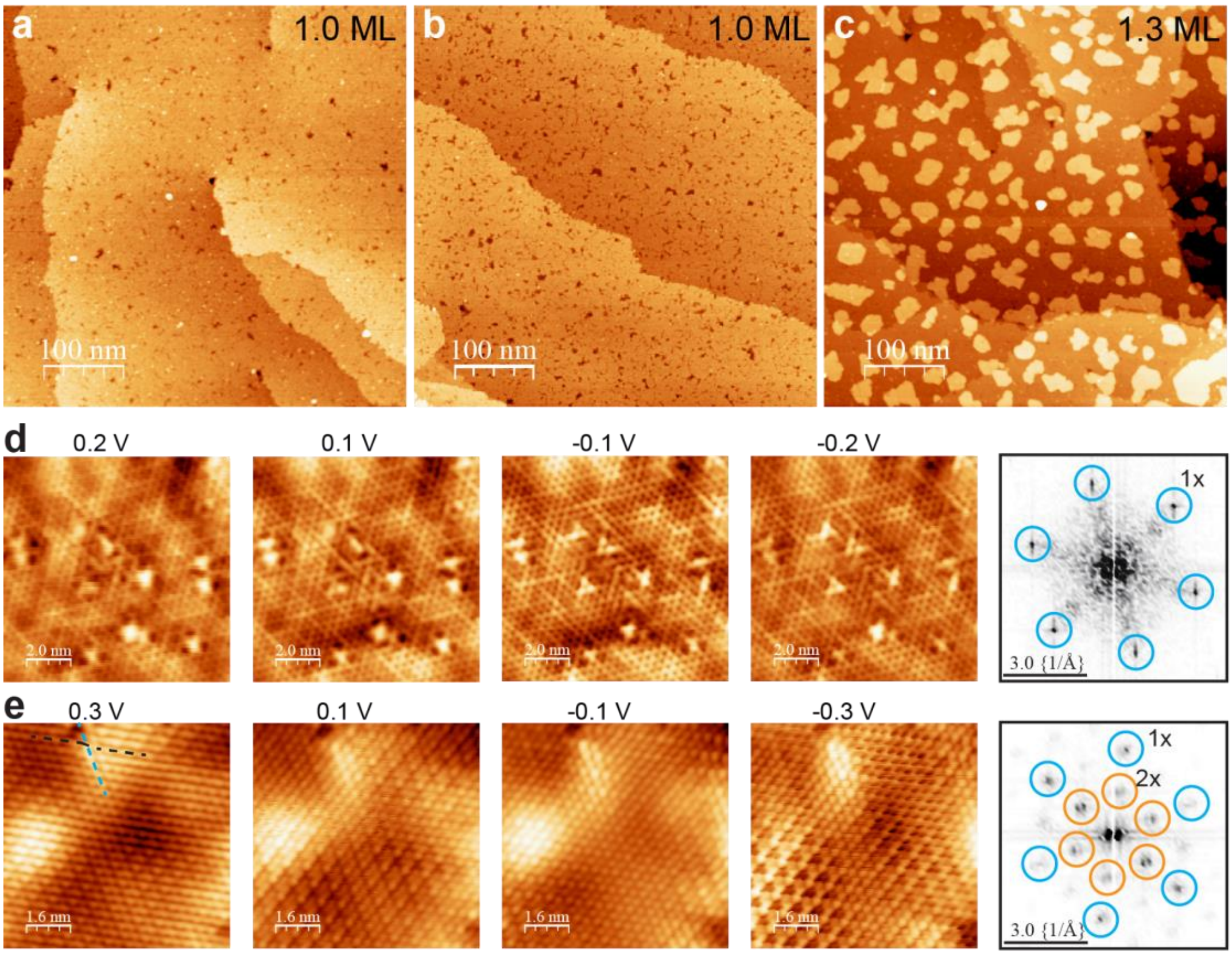

**Fig. 3. Single layer and bilayer $TiSe_2$ film grown on $SrTiO_3$(111) substrates.** (a)-(b) Topographic STM morphology of single layer $TiSe_2$ films grow on $SrTiO_3$(111) substrates. Setpoint: $V$ = 4.0 V, $I$ = 5.0 pA (a) and Setpoint: $V$ = 4.0 V, $I$ = 10 pA (b). (c) Bilayer $TiSe_2$ films grow on $SrTiO_3$(111) substrates. Setpoint: $V$ = 4.0 V, $I$ = 10 pA. (d) Atomic resolution STM image of single layer $TiSe_2$/STO(111) film and FFT of the STM image ($V$ = -0.1 V). Setpoint: $I$ = 100 pA with $V$ specified. (e) Atomic resolution STM image of bilayer $TiSe_2$/STO(111) film and FFT of the STM image ($V$ = -0.3 V). Setpoint: $I$ = 100 pA with $V$ specified. The splitting of the $2 \times 2$ CDW peaks in the FFT arises from the lattice distortion (marked by dashed black lines) across the domain boundary (dashed cyan line).

Next, we examine the epitaxial growth of single layer $TiSe_2$ film on STO(111) substrate. Before deposition, the STO(111) substrate is annealed in ultrahigh vacuum to obtain step terrace morphology (shown in Fig. S4). The growth of $TiSe_2$/STO(111) shows a Stranski–Krastanov growth mode (Fig. S1). As shown in Figs. 3(a) and (b), the $TiSe_2$ film grows in a layer-by-layer mode before a complete first layer forms prior to growth of subsequent layers. Subsequently, beyond the first layer thickness, the growth process continues through the nucleation and coalescence of the second or thicker islands (Fig. 3(c)). We notice while there are always crystalline imperfections such as voids with exposed substrates on the first layer, the second layer becomes much denser. The atomic resolution image on the first layer (Fig. 3(d)) shows a hexagonal lattice with noticeable defects on the surface. Despite signatures of three-fold symmetry (Fig. 3(d)), no long-range $2 \times 2$ CDW is observed in the FFT image, evidencing the suppression of CDW order in the first layer $TiSe_2$/STO. In contrast, the atomic resolution images of the second layer $TiSe_2$/STO film clearly reveal the $2 \times 2$ modulated charge order in real space as well as the $2 \times 2$ modulation in the FFT image (Fig. 3(e)).

The change of growth modes from Volmer–Weber mode in $TiSe_2$/BLG to Stranski–Krastanov mode in $TiSe_2$/STO indicates that the interfacial bonding is much stronger in the $TiSe_2$/STO heterostructure. We further studied the thermal stability of single layer $TiSe_2$/STO film by annealing the as-grown film grown at 208°C. The as-grown single layer $TiSe_2$/STO(111) film was consecutively annealed at 430°C, 480°C, and 530°C for one hour in ultra-high vacuum, respectively. As the annealing temperature increases, the crystalline quality of the film literally improves and larger amount of voids with exposed substrate is observed (Figs. 4(a)-(d)). Plentiful of three-lobe defects are observed in the as grown first layer $TiSe_2$ film (shown in Fig. 4(e)). These defects were interpreted as intercalated Ti in the vdW gap in bulk $TiSe_2$[25]. Thus, we assume these defects origin from the Ti atoms intercalated at the $TiSe_2$/STO interface. As the annealing temperature increases to 480°C, the Ti intercalation defects are absent and bright triangle defects assigned to interstitial Ti atom[25] appear (Fig. 4(g)). When the film is annealed at 530°C, few defects are observed (Fig. 4(h)), meaning the single layer $TiSe_2$/STO film becomes stoichiometric. Note that no signature of the $2 \times 2$ CDW order in the single layer $TiSe_2$/STO film is observed either in the as grown film or after annealing. Note that the single layer $TiSe_2$/STO film starts to decompose at 550°C, much higher than that in single layer $TiSe_2$/BLG film which is ~350°C. Here, the elevated decomposition temperature further confirms a stronger interfacial bonding in $TiSe_2$/STO than that in $TiSe_2$/BLG.

The typical dI/dV spectra taken at the single layer $TiSe_2$ film is shown in Fig. 4(i). A characteristic peak for the unoccupied state (marked by dashed lines) associate with Ti $3d$ orbitals[19,26–28] is obvious. This peak locates at 0.66 eV for single layer $TiSe_2$/BLG film, in contrast to the 0.43 eV for the as grown single layer $TiSe_2$/STO film. With the annealing temperature increases, the Ti $3d$ peak significantly shifts closer to Fermi level (Fig. 4(j)). After annealing at 430°C for 1 h, it shifts to 0.39 eV. Further annealing at 480°C and 530°C pushes the peak to 0.35 eV and 0.29 eV, respectively. The shift of the Ti 3*d* peak without other noticeable changes in the dI/dV spectra indicates that the Fermi level shifts up by 0.14 eV. Consequently, electron doping in $TiSe_2$ films is expected with the shift of Fermi level.

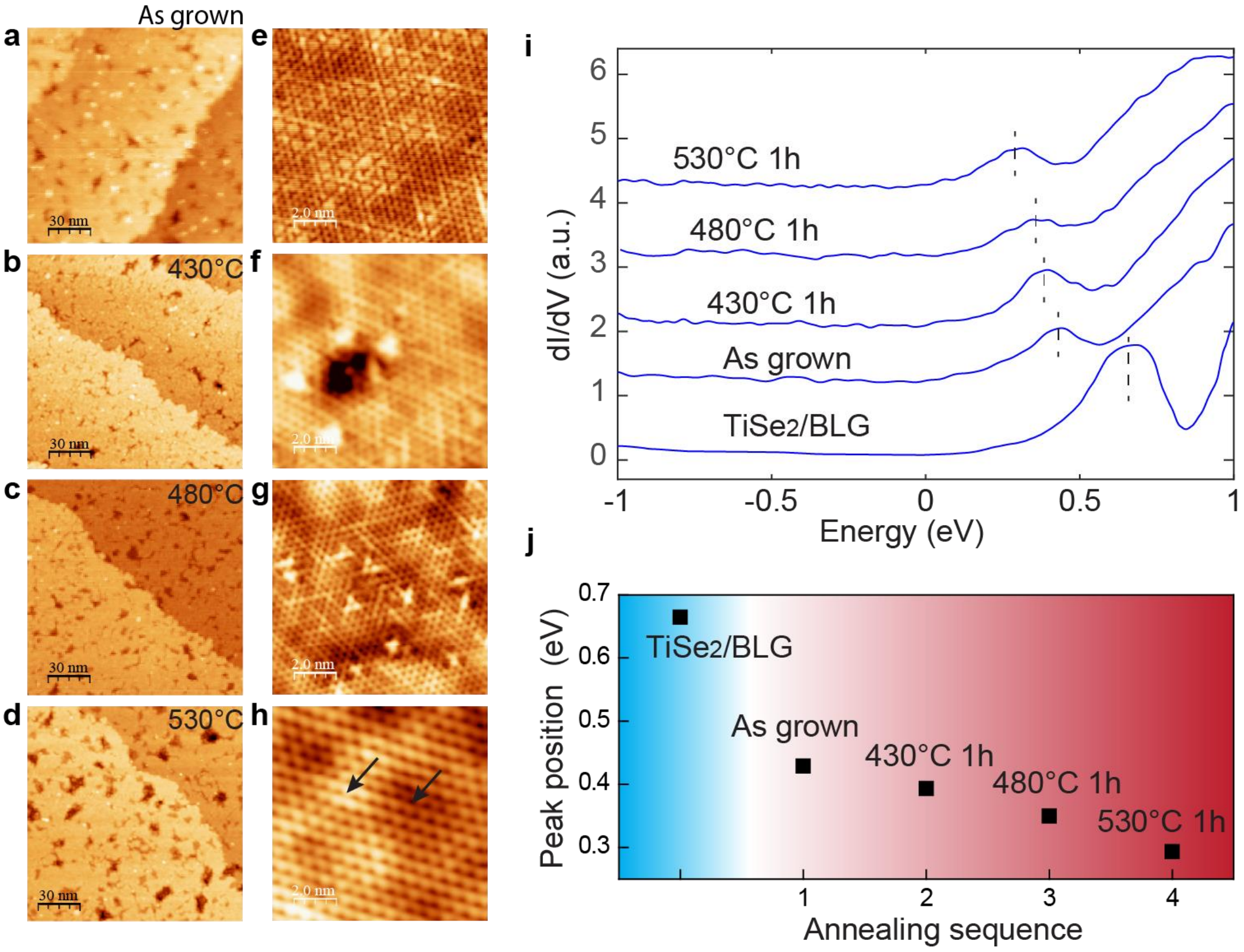

**Fig. 4. Single layer $TiSe_2$ film grown on $SrTiO_3$(111) substrates.** (a)-(d) Topographic STM morphology of as grown single layer $TiSe_2$/$SrTiO_3$(111) films and after annealing at 430°C, 480°C and 530°C for 1 hour, respectively. Setpoint: $V$ = 4.0 V, $I$ = 5.0 pA (a), $V$ = 4.0 V, $I$ = 10 pA (b), $V$ = 4.0 V, $I$ = 10 pA (c) and $V$ = 4.0 V, $I$ = 5 pA (d). (e)-(h) Atomic resolution images of single layer $TiSe_2$/STO films in (a)-(d). Setpoint: $V$ = 100 mV, $I$ = 100 pA (e), $V$ = 4.0 V, $I$ = 10 pA (f), $V$ = -0.1 V, $I$ = 100 pA (g) and $V$ = -50 mV, $I$ = 100 pA (h). Black arrows in (h) indicate high/low contrast features corresponding to the Moiré superlattice formed between $TiSe_2$ and the STO(111) substrate. (i) dI/dV spectra of single layer epitaxial grown on BLG/SiC(0001) and STO(111). The as grown single layer $TiSe_2$/STO(111) film is subsequently annealed at 430°C, 480°C and 530°C. The typical peak is marked by black dashed lines. (j) Summarized peak position marked by dashed black lines in (i).

The consistent shift direction of the Ti 3*d* peak toward the Fermi level with increasing annealing temperature (Fig. 4(j)) signifies a continuous enhancement of electron doping in the single layer $TiSe_2$/STO films. This charge doping is inferred to arise from two primary mechanisms. First, elevated annealing temperatures promote enhanced interfacial charge transfer. The annealing process strengthens the chemical bonding at the $TiSe_2$/STO interface, thereby facilitating more efficient electron transfer from the STO substrate to the $TiSe_2$ layer. Second, the concurrent improvement in crystalline quality and reduction in defect density may mitigate self-doping effects, an important consideration in low-dimensional chalcogenides, thereby influencing the observed energy shift of the Ti 3*d* orbital states. Collectively, these interconnected factors contribute to the systematic modulation of carrier density in single layer $TiSe_2$/STO, which directly correlates with the annealing-induced suppression of the CDW order.

Next, we look into the energy band profile across the single layer $TiSe_2$/substrate heterostructures. The work function of $TiSe_2$ ($\Phi(TiSe_2) = 5.3$ eV[29]) is larger than that of the semiconductor Nb-doped STO ($\Phi(STO) = 4.5$ eV[30]) and metallic bilayer Graphene/6H-SiC(0001) ($\Phi(BLG) = 4.30$ eV[31]). In Fig. 5(a), we illustrate the $TiSe_2$/STO heterostructure associates with the interface between a semiconductor and a metal. The Fermi level mediated electron transfer is expected at the interface. Electrons in STO transfer to $TiSe_2$ to compensate for the large work function difference $\Delta\Phi = 0.8$ eV. Such an electron transfer process terminates when the Fermi levels of both systems align together to reach a thermal equilibrium. Consequently, the energy bands in STO bend upward to accommodate such an alignment, as shown in Fig. 5(b). Further annealing promotes the electron density in $TiSe_2$ and pushes up the Fermi level, consistent with the peak shift in the dI/dV spectra (Figs. 4(i) and 4(j)).

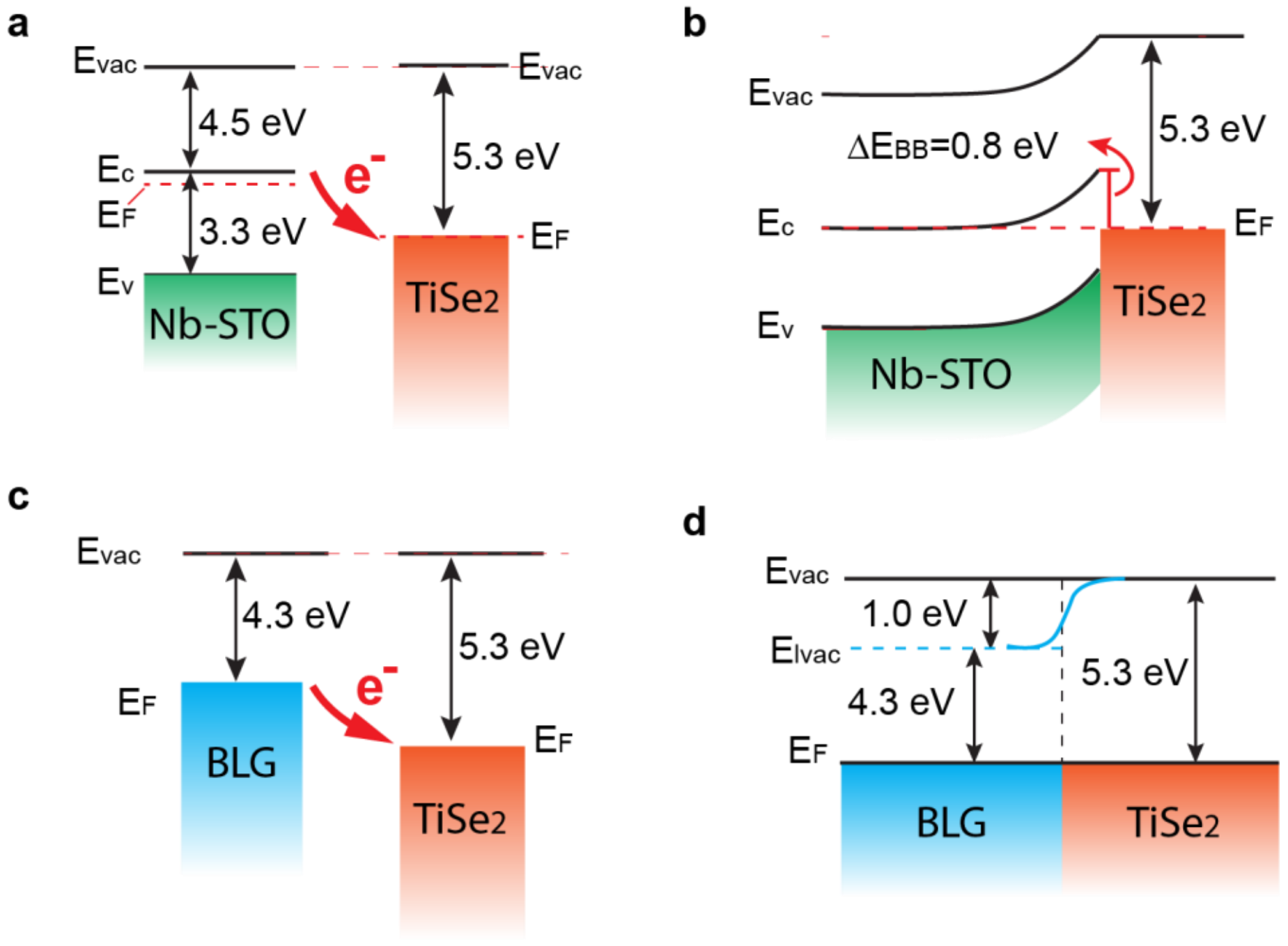

**Fig. 5. Band alignment in $TiSe_2$/BLG and $TiSe_2$/STO heterostructures.** (a) Energy band diagram for isolated Nb-doped STO (a semiconductor) and $TiSe_2$ (a metal). (b) Energy band profile across the the $TiSe_2$/STO interface. Band bending is expected due to different work functions. (c) Energy band diagram for two isolated metals with different work functions. (d)

Metal-metal interface formed after electron transfer. $E_{vac}$ and $E_{lvac}$ represent vacuum level and local vacuum level. $E_c$, $E_v$ and $E_F$ stand for conduction band, valence band and Fermi level, respectively.

The $TiSe_2$/BLG heterostructure illustrates a metal-metal interface in Fig. 5(c). At a metal-metal interface, the Fermi levels of the two metals naturally align due to the continuous band of available states, allowing for rapid charge transfer to achieve equilibrium. The local vacuum level $E_{lvac}$ is essentially step-wise discontinuous, but would actually transition in a continuous manner across the interface. Contact potential $\Delta V = \Phi(TiSe_2) - \Phi(BLG) = 1.0$ eV at the metal-metal interface is discerned (Fig. 5(d)). In $TiSe_2$/BLG, a metal-metal interface, charge transfer occurs readily due to the alignment of Fermi levels, while in $TiSe_2$/STO, a metal-semiconductor interface, the charge transfer is heavily influenced by the band alignment and can be significantly hindered by a potential barrier depending on the work functions of the materials involved. More electron doping at the $TiSe_2$/STO than the $TiSe_2$/BLG heterostructure is evinced by the shift of the dI/dV spectra (Figs. 4(i) and 4(j)).

Herein, we discuss the key parameters governing the absence of CDW ordering in single layer $TiSe_2$/STO films. The stark contrast in CDW behavior between the 480 °C and 530 °C annealed films highlight the competing effects of defect scattering and interfacial charge doping on CDW stability. For the 480 °C-annealed film, the high defect density likely dominates CDW suppression by breaking long-range order, whereas the 530 °C-annealed film with reduced defects and a sharp $TiSe_2$/STO interface exhibits CDW quenching driven by interfacial charge transfer. This interpretation is supported by the observation of Moiré superlattices in the 530 °C annealed film (marked by black arrows in Fig. 4(h)), which implies strong interfacial coupling conducive to charge doping.

The interfacial effect is one inevitable factor in single layer $TiSe_2$/STO heterostructure. First, due to different work functions, upward band bending at the STO side constitutes a major charge transfer to $TiSe_2$. Usually the interfacial charge transfer is strongly limited by the thickness of the epitaxial films due to screening from the films. This is in line with the revisit of CDW order in the second layer $TiSe_2$/STO films (Fig. 3e) where the interlayer screening blocks the charge transfer from the STO substrate. Thus, the suppression of CDW order in the first layer $TiSe_2$/STO can be due to overdoping of electrons. This is consistent with the previously reported single layer $TiSe_2$/STO films where suppression of CDW order is demonstrated by angle-resolved photoemission spectroscopy due to electron doping[21]. Furthermore, the growth mode changes from Volmer–Weber mode for $TiSe_2$/BLG to Stranski–Krastanov mode in $TiSe_2$/STO, indicating a stronger interface bonding between $TiSe_2$/STO than that in $TiSe_2$/BLG. This is confirmed by the decomposition temperature of 350°C on BLG substrate, much lower than that on STO substrate (550°C). All these experimental signatures suggest the crucial role of interfacial effects at the $TiSe_2$/STO heterostructure.

Charge doping, arising from interfacial charge transfer between the film and substrate, directly modulates the carrier density in the low-dimensional layer, thereby tuning critical interactions that govern the stability of collective quantum phases such as charge density waves and superconductivity. Concurrently, band bending induces a spatial redistribution of the electronic potential at the interface, reshaping the band alignment, modifying the effective band gap, and even creating confined electronic states within the interfacial region. Here, we provide one case to control the CDW phase by the interface interactions. Previous report has shown that the interface engineering can introduce to interface-enhanced superconductivity in the case of FeSe/STO[17], where charge transfer and interfacial electron-phonon coupling is evidenced by various techniques[32,33]. Understanding and manipulating charge doping and band bending thus represent a cornerstone of interface engineering, offering unprecedented opportunities to design functional low-dimensional devices and explore emergent quantum physics at the nanoscale.

In summary, we report the suppression of CDW in single layer $TiSe_2$ by interfacial effects. By employing $SrTiO_3(111)$ substrates, the CDW in the first layer $TiSe_2$ is strongly suppressed while it recovers in the second layer film. The distinct growth modes as well as signatures of band bending behavior strongly indicates much stronger interfacial effect in $TiSe_2$/STO heterostructure. Our results not only provide experimental evidence for interface-engineered quantum states but also offer a promising platform for further exploration of exotic quantum phases in the extreme two-dimensional limit.

## Supplementary Material

Schematic diagram of three types of growth mode; MBE grown $TiSe_2$ films on Graphene/SiC(0001) substrate; Chiral CDW pattern in single layer $TiSe_2$/BLG film; Topographic STM images of STO(111) substrates; Atomic resolution image of single layer $TiSe_2$/STO(111) film; Charge density wave in single layer and bilayer $TiSe_2$/STO(111) and single layer $TiSe_2$/BLG films

## Acknowledgements

We acknowledge support from the National Key Research and Development Program of China (2023YFB3809600, 2024YFE0213500), National Natural Science Foundation of China (Grant No. T2495211, 12304210), Young Top Talents in “Xingliao Talent Program” of Liaoning Province (XLYC2403120), Natural Science Foundation of Liaoning Province (2023-BSBA-085), and Fundamental Research Funds for the Central Universities (DUT24RC(3)015, DUT24RC(3)039).

# AUTHORDECLARATIONS

## Conflict of Interest

The authors have no conflicts to disclose.

## Author Contributions

Yongqing Cai, Zixuan Wu and Yunlong Liu contributed equally to this work.

# DATA AVAILABILITY

The data that support the findings of this study are available from the corresponding authors upon reasonable request.